\documentclass[11pt,letterpaper]{article}
\usepackage[letterpaper,left=1.04in,right=1.04in,top=1.00in,bottom=1.00in,headheight=15pt,headsep=14pt,footskip=25pt]{geometry}
\usepackage[T1]{fontenc}
\usepackage{amsmath,amssymb,amsthm,mathpazo}
\usepackage[scaled=.91]{helvet}
\usepackage{microtype,graphicx,booktabs,xcolor,fancyhdr,titlesec,caption,cite}
\definecolor{ink}{HTML}{142F46}
\definecolor{sea}{HTML}{006D66}
\definecolor{slate}{HTML}{50667A}
\usepackage[colorlinks=true,citecolor=sea,linkcolor=sea,urlcolor=sea,pdftitle={How Far Can Clinical Trials Be Compressed? Information Limits for Digital Twins and Virtual Cells},pdfauthor={Peng Wang}]{hyperref}
\fancypagestyle{first}{\fancyhead{}}
\titleformat{\section}{\Large\bfseries\color{ink}}{\thesection}{.6em}{}
\titleformat{\subsection}{\normalsize\sffamily\bfseries\color{sea}}{\thesubsection}{.6em}{}
\titlespacing*{\section}{0pt}{12pt}{6pt}
\titlespacing*{\subsection}{0pt}{9pt}{3pt}
\newtheorem{theorem}{Theorem}
\newtheorem{corollary}{Corollary}
\newcommand{\KL}{D_{\mathrm{KL}}}
\newcommand{\Pp}{\mathbb P}
\newcommand{\E}{\mathbb E}
\newcommand{\R}{\mathbb R}

\newcommand{\pos}[1]{\left[#1\right]_+}
\newcommand{\doi}[1]{\href{https://doi.org/#1}{doi:\,#1}}
\newcommand{\topic}[1]{\textbf{\color{ink}#1}\enspace}
\begin{document}
\thispagestyle{first}
{\sffamily\small\bfseries\color{sea}MATHEMATICAL STATISTICS \enspace / \enspace CLINICAL TRIAL DESIGN\par}
\vspace{9pt}
{\fontsize{23}{26}\selectfont\bfseries\color{ink}How Far Can Clinical Trials Be Compressed?\par}
{\fontsize{16}{20}\selectfont\color{ink}Information Limits for Digital Twins and Virtual Cells\par}
{\sffamily\bfseries\color{ink}Peng Wang\par}
\vspace{7pt}
{\color{sea}\hrule height 1pt}
\vspace{9pt}
{\sffamily\bfseries\color{ink}Abstract\par}
{\small
A model can forecast a patient's trajectory accurately while missing the effect of a new treatment. How much real follow-up can such a forecast replace? We study the earliest fixed analysis date at which a randomized trial can distinguish no benefit from a specified benefit with uniform error guarantees. A data-processing bound separates evidence from new measurements from computation on existing records. For Gaussian treatment contrasts with staggered follow-up, we derive the exact minimax power when the early and clinical effects differ by at most $B$. The result separates gains from within-patient correlation and from an externally justified bound on treatment-effect error. Inverting it gives the largest admissible $B$ for any proposed deadline. Before any clinical outcomes mature, no number of early observations can resolve a target gap $\delta$ if $2B\geq\delta$. With partial follow-up, early observations can still improve precision even without a credible bound. In a synthetic design, the earliest feasible date moves from month 32 to month 23 at $B=0.1\delta$. A grouped reanalysis of 23 published contrasts from 20 trials illustrates why a strong predictive fit alone cannot certify this assumption. The results give a validation target for multiscale models and a limit on what simulated patients can establish.\par}
\vspace{4pt}
{\small\textit{Keywords}\quad minimax testing, delayed outcomes, surrogacy, digital twins, virtual cells\par}

\section{What can a model buy in months?}
Suppose a trial measures a molecular response at three months and a clinical outcome at eighteen months. A sponsor wants a reliable efficacy decision at month 18 of recruitment. A team offers three improvements: a more accurate prediction of untreated disease, a larger library of simulated cells, and an early score that tracks the treatment effect across trials. Which improvement could make the deadline attainable?

The answer depends on what differs between two plausible worlds. A cell model may identify a promising therapy before enrollment. A baseline score may reduce variation among participants. A short-term response measured after randomization may distinguish treatment from control long before the clinical outcome is observed. Only the last comparison directly measures an early effect in this trial. Its interpretation still depends on the relationship between the two effects.

We define \emph{compression} as a reduction in the time needed for a decision at fixed error limits, target population and clinical effect gap. We derive a sharp answer in a tractable experiment, then ask what a team would have to validate to use it. The analysis concerns evidence for efficacy. Safety surveillance, ethics review and regulatory decisions have separate requirements.

The error tolerance has a sharp threshold. If a proposed early score has a worst-case error equal to one quarter of the target effect gap, an early-only design needs four times as many observations as it would with zero error, before rounding. At half the gap, the required number becomes infinite. Once clinical outcomes arrive, a different source of information becomes available: the correlation of the two measurements within randomized blocks.

\newpage
\section{What current models actually establish}
\subsection{Virtual cells predict a response in a specified context}
The virtual-cell program seeks models that generalize across cellular states and interventions \cite{bunne}. Wei et al.\ evaluated 27 methods on 29 datasets using six metrics \cite{wei}. The 2026 Virtual Cell Challenge explicitly tested transfer to unfamiliar cellular contexts \cite{arc}. Its organizers report that nearly all evaluated targets had measurements in other cell lines, making transfer from existing observations a meaningful comparator \cite{wrap}. The December 2026 CellGemma release reports advances in predicting treatment-specific changes in gene expression \cite{gemma}. The challenge summary and model release are first-party reports.

These results motivate a precise distinction. A molecular model can help choose which intervention to study. It can also help construct a score from a new patient specimen. The score then inherits variation from the specimen, assay, patient and treatment. None of the cellular benchmarks supplies a bound on the difference between a randomized clinical effect and a predicted effect in a new population.

\subsection{Patient-level digital twins can improve precision}
We use \emph{digital twin} in the restricted sense of a patient-specific prognostic model locked before outcome analysis. Prognostic adjustment can improve a randomized comparison while retaining actual controls \cite{schuler,fda}. In the simplest balanced linear model, residualizing against a baseline score with partial correlation $r$ multiplies the remaining variance by $1-r^2$ relative to the same analysis without the score. This approximation presumes a common slope and comparable correlations in both arms.

Wang et al.\ reported week-96 partial correlations of 0.30--0.39 in AWARE and roughly 9--15\% residual variance reduction \cite{wang}. In a distinct retrospective simulation using Alzheimer's disease data, Andrews et al.\ estimated 9.5--19.0\% fewer participants under a specified simulated effect \cite{andrews}. Neither estimate measures the calendar time saved in a prospective trial. Even perfect recruitment efficiency cannot by itself reveal a delayed outcome.

\subsection{The missing quantity is an error on the effect scale}
Surrogate validation separates association within patients from association between treatment effects across randomized comparisons \cite{buyse}. Earlier work uses short-term observations to improve interim inference \cite{galbraith,lancker}. Recent work also learns composite scores specifically to predict effects across experiments \cite{plugin}. We bring these questions together by asking how much systematic disagreement a fixed deadline can tolerate.

\begin{center}\small
\begin{tabular*}{\linewidth}{@{\extracolsep{\fill}}p{.24\linewidth}p{.32\linewidth}p{.36\linewidth}@{}}
\toprule
\textbf{Model output} & \textbf{Evidence to collect} & \textbf{Role in the calculation}\\
\midrule
Cellular response & Independent contexts and a strong transfer baseline & Select candidates or define a score before validation\\
Baseline prognosis & Residual variance on external patients in each arm & Changes the noise scale $v$\\
Early patient score & Paired early and late records & Estimates residual correlation $\rho$\\
Predicted trial effect & Comparisons across therapies and populations & Informs the sensitivity range for $B$\\
\bottomrule
\end{tabular*}
\end{center}
\newpage
\section{Information available by a deadline}
Let $\theta$ be a treatment effect oriented so that larger values favor the intervention. We compare $H_0:\theta\leq0$ with $H_1:\theta\geq\delta$ for a fixed $\delta>0$. For $0<\alpha,\beta<1/2$, a decision $\phi_T$ at calendar date $T$ must satisfy
\begin{equation}
 \sup_{P\in H_0}\Pp_P(\phi_T=1)\leq\alpha,\qquad
 \inf_{P\in H_1}\Pp_P(\phi_T=1)\geq1-\beta .
 \label{errors}
\end{equation}
A decision of one asserts benefit. The gap specifies where power must be guaranteed. We do not require a particular power at intermediate effects.

\subsection{A necessary condition for any observation process}
Let $P_j^T$ be the law of the observed record in world $j$, including external training information if it varies across worlds. For any null and alternative pair, data processing through $\phi_T$ gives
\begin{equation}
 \KL(P_1^T\Vert P_0^T)\ \geq\
 \operatorname{kl}(1-\beta,\alpha),\quad
 \operatorname{kl}(p,q)=p\log\frac pq+(1-p)\log\frac{1-p}{1-q}.
 \label{kl}
\end{equation}
Here and below logs are natural. The inequality follows by monotonicity of binary divergence for $p>q$. This change-of-measure argument also applies to sequentially acquired records \cite{kaufmann}. With a common adaptive policy, the chain rule sums the expected conditional divergences of new observations given the history. Actions sampled from the same policy given that history contribute zero conditional divergence.

In particular, if $S$ denotes simulated trajectories generated from records $D$ by a common kernel $K$, then $\KL(P_1^D K\Vert P_0^D K)=\KL(P_1^D\Vert P_0^D)$ for the joint record $(D,S)$. If only $S$ is retained, divergence can decrease. Computation can make evidence easier to use. New assays or external observations can add evidence. Repeated simulation conditional on the same inputs cannot distinguish worlds with identical input laws.

\subsection{A trial with partially observed follow-up}
\begin{center}
\includegraphics[width=.97\linewidth]{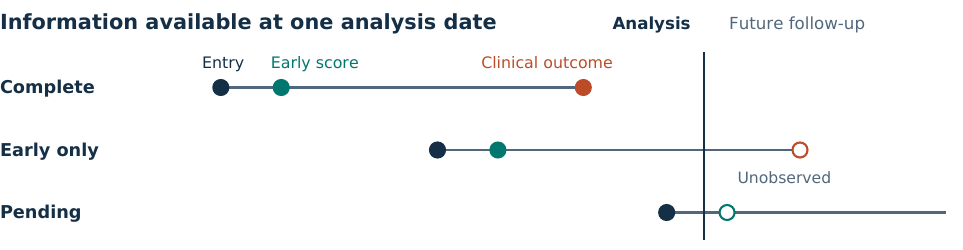}
\captionof{figure}{Each row shows one enrollment cohort. Filled markers are observed. An open marker is a future measurement. Pending cohorts supply no outcomes at the analysis date.}
\end{center}
At $T$, let $m$ independent randomized blocks have both a clinical contrast $Y$ and an early contrast $X$. Another $k$ blocks have only $X$. A block can be a treated participant paired with an independent control, with both differences taken in the same direction. Counts refer to blocks throughout. We condition on the counts and assume complete ascertainment on a fixed schedule, with enrollment time independent of outcomes.
\newpage
\section{Exact minimax power with a bounded effect error}
For independent blocks with a locked score in clinical units, assume the adjusted law
\begin{equation}
 \binom{Y}{X}\sim N\!\left(\binom{\theta}{\theta+b},
 v\begin{pmatrix}1&\rho\\ \rho&1\end{pmatrix}\right),
 \qquad |b|\leq B,\quad 0\leq\rho<1,\quad v>0 .
 \label{model}
\end{equation}
An early-only block follows the marginal law of $X$. The offset $b$ is shared by blocks but may vary across worlds. It measures error in the \emph{mean treatment effect}. Increasing enrollment does not shrink it. We take $v,\rho,B$ as known. Section~\ref{vector} allows unequal variances.

Write $z_p=\Phi^{-1}(p)$ for a standard normal quantile, $c=z_{1-\alpha}+z_{1-\beta}$, and $[x]_+=\max(0,x)$. For $m+k>0$ set
\begin{equation}
 h=\frac{m}{1-\rho^2}+k,\qquad
 u_0=\frac{m\rho\delta}{m+k(1-\rho^2)},\qquad
 F=\frac{m\delta^2(m+k)}{m+k(1-\rho^2)}.
 \label{constants}
\end{equation}
\begin{theorem}[Sharp separation at a fixed date]\label{main}
Under \eqref{model}, the largest worst-case power of any level-$\alpha$ test is
\begin{equation}
 \boxed{\quad \Phi(D_B-z_{1-\alpha}),\qquad
 D_B^2=\frac{F+h\pos{\delta-2B-u_0}^2}{v}.\quad}
 \label{front}
\end{equation}
Consequently \eqref{errors} is attainable if and only if $D_B\geq c$. With no observations set $D_B=0$, allowing randomization.
\end{theorem}
\begin{proof}
Stack the observed contrasts in $Z$ with covariance $V$. For effect difference $d\geq\delta$ and early difference $u\in[d-2B,d+2B]$, the squared Mahalanobis distance between mean vectors is
\begin{equation}
 Q(d,u)=\frac{1}{v}\left\{m d^2+\frac{m(u-\rho d)^2}{1-\rho^2}+k u^2\right\}.
 \label{quad}
\end{equation}
Scaling $(d,u)$ by $\delta/d$ preserves feasibility and weakly decreases $Q$. At $d=\delta$, completing the square gives $vQ=F+h(u-u_0)^2$. Since $0\leq u_0\leq\delta$, the minimizing gap is $u_*=\max(u_0,\delta-2B)$. Take boundary effects $0,\delta$ and offsets $b_0=(\delta-u_*)/2$, $b_1=-b_0$.

For their means $\mu_0,\mu_1$ put $w=V^{-1}(\mu_1-\mu_0)$. The simple-pair Neyman--Pearson power bounds the composite problem from above. To attain it, reject if $w^\top(Z-\mu_0)>z_{1-\alpha}D_B$. Convexity of the two mean sets implies $w^\top(\mu-\mu_0)\leq0$ for every null mean and $w^\top(\mu-\mu_1)\geq0$ for every alternative mean, by differentiating squared distance along feasible segments \cite{gold}. The score has variance $D_B^2$ and boundary means $0,D_B^2$. If $D_B=0$ the laws overlap and a level-$\alpha$ coin attains the bound.
\end{proof}
\topic{Mutual information interpretation.} Put equal prior mass on the two supporting worlds, indexed by $J$. Their log likelihood ratio under the alternative is $D_B^2/2+D_BG$, where $G\sim N(0,1)$. Symmetry gives the information in bits as
\[
 I(J;Z)=1-\E_G\log_2\!\left(1+\exp(-D_B^2/2-D_BG)\right).
\]
Attenuation plus independent Gaussian noise can reduce separation. Data processing thus makes the closest pair least informative under this prior.
\newpage
\section{What must a model achieve to save time?}
The least favorable Kullback--Leibler (KL) divergence is $D_B^2/2$ nats. Equation~\eqref{front} converts it to exact power, whereas \eqref{kl} is only necessary. At one-sided $\alpha=0.025$ and $1-\beta=0.90$, the general bound requires at least 3.00 nats (rounded). The Gaussian experiment requires $c^2/2=5.25$ nats. The equal-prior binary experiment at this threshold transmits 0.808 bits by numerical integration. The two numbers measure different quantities. Directed divergence can grow without limit while the information about one binary label is at most one bit.

\subsection{An inverse calculation for a proposed deadline}
\begin{corollary}[Largest tolerable effect error]\label{inverse}
If $F\geq vc^2$, every $B\geq0$ is admissible. Otherwise the deadline is feasible precisely when
\begin{equation}
 0\le B\le B_{\max}(T)=
 \frac{\delta-u_0-\sqrt{(vc^2-F)/h}}{2}.
 \label{inverseformula}
\end{equation}
A negative right side rules out the deadline even for $B=0$.
\end{corollary}
\begin{proof}
For $F<vc^2$, the positive part in \eqref{front} must be at least $\sqrt{(vc^2-F)/h}>0$. Hence the claim.
\end{proof}

\topic{No clinical outcomes yet.} When $m=0$, $D_B^2=k[\delta-2B]_+^2/v$. Two effects separated by $\delta$ can produce identical early distributions if $B\geq\delta/2$. Below that threshold the required number of early blocks is
\begin{equation}
 k_{\min}=\left\lceil\frac{vc^2}{(\delta-2B)^2}\right\rceil .
 \label{early}
\end{equation}
Raising $B/\delta$ from 0 to 0.25 quadruples the requirement before rounding. At 0.45 it multiplies it by 100. The boundary is a statement about uniform inference under the allowed errors. A stronger structural model could exclude the indistinguishable pair.

\topic{Some outcomes have matured.} With $m>0$ and unrestricted $b$, $D_B^2=F/v$. For $k>0$ the unbiased estimator
\begin{equation}
 \widehat\theta=\overline Y_m-\rho\frac{k}{m+k}
 (\overline X_m-\overline X_k),\qquad
 \operatorname{Var}(\widehat\theta)=\frac vm
 \left(1-\rho^2\frac{k}{m+k}\right)
 \label{control}
\end{equation}
uses the difference between the complete and early-only groups' early means. Both means include the same $b$, which cancels. Direct covariance expansion proves the variance formula. The standardized squared gap equals $F/v$. For fixed $m$, even infinitely many early-only blocks can improve effective precision by at most $1/(1-\rho^2)$ relative to $Y$ alone. If $k=0$, unrestricted early effects add no precision.

\topic{Calendar time.} For a specified accrual schedule, set $T_*=\min\{T:D_B(T)\geq c\}$ over planned dates, with infinity for an empty set. Choose the date from the design parameters before examining comparative outcomes. Choosing the first significant result over repeated looks changes the error calculation. Sequential designs require their own monitoring boundaries \cite{adaptive}.
\newpage
\section{A numerical experiment with delayed outcomes}
We assume 20 independent blocks enter at the end of each month from month 1 through month 18. Early measurements arrive three months after entry, clinical measurements after eighteen. At integer months,
\[
 m(T)=\min\{360,20[T-18]_+\},\quad
 k(T)=\min\{360,20[T-3]_+\}-m(T).
\]
We set $\delta=0.20$, $\rho=0.65$, $\alpha=0.025$ one-sided and power $0.90$. Reference variance is $v=1$ per block. A second scenario assumes adjustment reduces both marginal variances to $0.88$ with unchanged $\rho$ and $B$. This is a sensitivity analysis. The twin studies in Section 2 do not establish joint variance reduction for these endpoints.

\begin{center}
\includegraphics[width=.965\linewidth]{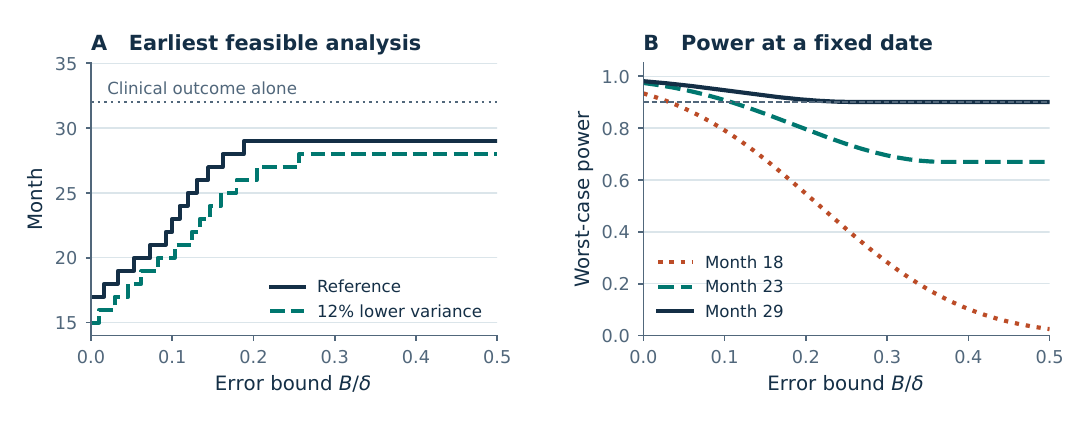}
\captionof{figure}{Effect error and time to evidence. A. Earliest scheduled month meeting both error targets. The dotted reference uses only the clinical outcome at $v=1$. B. Minimax power at three fixed dates for $v=1$. The dashed horizontal guide marks 90\% power.}
\end{center}

\begin{center}\small
\begin{tabular*}{\linewidth}{@{\extracolsep{\fill}}lrrrrr@{}}
\toprule
&\multicolumn{4}{c}{Reference variance $v=1$}& $v=0.88$\\
\cmidrule(lr){2-5}
\textbf{Evidence used} & Month & $m$ & $k$ & Power & Month\\
\midrule
Clinical outcome alone & 32&280&80&0.917&30\\
Both, $B=0$ &17&0&280&0.917&15\\
Both, $B=0.05\delta$ &19&20&300&0.903&18\\
Both, $B=0.10\delta$ &23&100&260&0.908&20\\
Both, $B=0.15\delta$ &27&180&180&0.907&24\\
Both, unrestricted $b$ &29&220&140&0.901&28\\
\bottomrule
\end{tabular*}
\captionof{table}{Synthetic design. Counts describe all available blocks, including those ignored by a clinical-only analysis. Each row represents a separately planned fixed date.}
\end{center}
Clinical outcomes alone require 263 complete blocks before cohort rounding. At month 18, only early outcomes are available. Equation~\eqref{inverseformula} requires $B/\delta\leq0.0321$ at $v=1$. Month 23 tolerates $0.1083$. By month 29 the within-block association alone suffices. Even with an early score of unknown effect bias, paired measurements save three months in this design.

\newpage
\section{How large are errors in a published example?}
We used the 23 treatment comparisons in Table 2 of Nie et al.\ \cite{nie}, covering 20 randomized trials of adjuvant therapy for pancreatic cancer. These published estimates allow a check of effect prediction, without access to individual records. This example concerns conventional endpoints. It illustrates a validation task that a proposed digital score would also face.

For comparison $i$, define $x_i=-\log(\widehat{\mathrm{HR}}_{\mathrm{DFS},i})$ and $y_i=-\log(\widehat{\mathrm{HR}}_{\mathrm{OS},i})$, where DFS denotes disease-free survival and OS overall survival. We fit $y=a+sx$ by unweighted least squares, holding out an entire trial at a time. Three contrasts from one trial and two from another remain together in their respective folds. We retain the source table's orientation and rounded point estimates. Unlike the original meta-analysis, each contrast receives equal weight.

\begin{center}
\includegraphics[width=\linewidth]{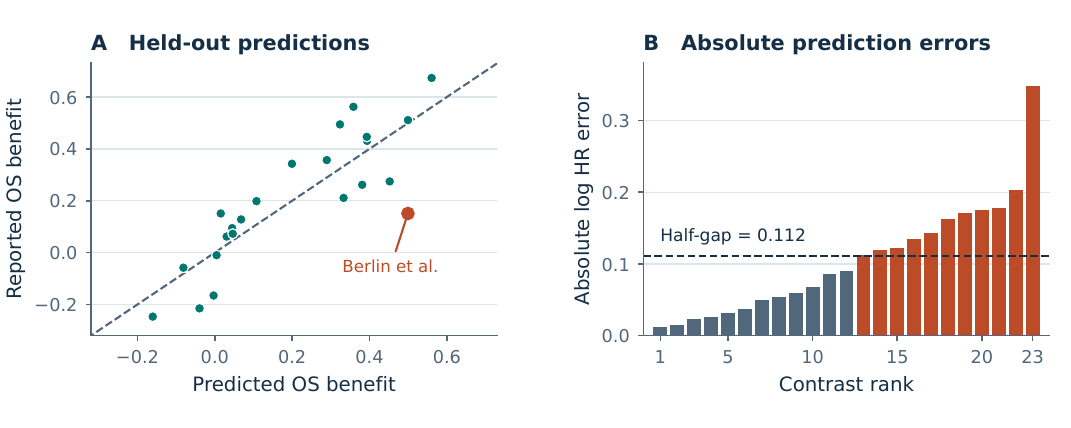}
\captionof{figure}{Prediction across held-out trials. A. The dashed line denotes equality of predicted and reported OS benefit on the negative log hazard-ratio scale. B. Contrast errors sorted by size. The horizontal line illustrates half the log effect gap for a target hazard ratio of 0.80.}
\end{center}

The full-data regression has intercept 0.0034, slope 0.723 and $R^2=0.763$. The held-out statistic $1-\sum_i(y_i-\widehat y_{-g(i)})^2/\sum_i(y_i-\bar y)^2$ is 0.714, where $g(i)$ is the trial index and predictions are evaluated at $x_i$. Median absolute error is 0.091 and root mean squared error is 0.131. The largest error, 0.348, comes from the Berlin comparison, with predicted benefit 0.499 and reported benefit 0.151.

For an illustrative gap $\delta=-\log(0.80)=0.223$, 11 of 23 absolute errors exceed $\delta/2=0.112$. Repeating all fits after excluding the largest-error study gives 9 of 22. Excluding both multi-comparison trials instead gives 7 of 18. These are descriptive sensitivity checks, with the first exclusion selected after inspection.

\topic{Interpretation.}
Both hazard ratios have sampling error and share patients. Their covariance is unavailable in the extracted table. Follow-up and trial designs also vary. The residuals therefore mix sampling noise, transport error and fitting uncertainty. They neither estimate a deterministic $B$ nor establish the frequency of true violations. We do not apply the block model to censored survival times. The exercise exposes the distance between an aggregate fit statistic and a guarantee for a new therapy.

\newpage
\section{From a model benchmark to a trial design}\label{vector}
\subsection{Multiple early measurements}
A model may provide a panel of molecular, imaging and clinical scores. Assume a complete block has mean $(\theta,a\theta+b)$ with fixed $a\in\R^p$, $b$ in a compact convex set $\mathcal B$, and known positive definite covariance $\Sigma$. An early-only block has covariance $\Sigma_{XX}$, the early principal submatrix. With $q=(\delta,u^\top)^\top$, the exact squared distance becomes
\begin{equation}
 D^2=\min_{u\in a\delta+\mathcal B-\mathcal B}
 \left\{m q^\top\Sigma^{-1}q+k u^\top\Sigma_{XX}^{-1}u\right\}.
 \label{vectorlaw}
\end{equation}
Indeed, $\mathcal B-\mathcal B$ is convex and contains zero, so the scaling step in Theorem~\ref{main} applies. A minimizing difference is attained by two admissible offsets. The same supporting hyperplane gives exact power. This includes unequal variances and correlated scores. Without mature outcomes, the early experiment is powerless beyond size exactly when $-a\delta\in\mathcal B-\mathcal B$ for $k>0$. Many correlated measurements can share one unresolvable systematic error.

\subsection{Which stage of a multiscale model needs improvement?}
Let $s$ denote the true effect on a cellular measurement and $\widetilde s$ the effect predicted by a locked model. Let $f$ be a mapping into clinical effect units, with Lipschitz constant $L$ on the relevant domain. If $\|\widetilde s-s\|\le e_{\rm cell}$ and $|f(s)-\theta|\le e_{\rm clinical}$, the triangle inequality gives
\begin{equation}
 |f(\widetilde s)-\theta|\le L e_{\rm cell}+e_{\rm clinical}.
 \label{chain}
\end{equation}
For an early score whose expected contrast equals $f(\widetilde s)$, a sufficient condition is $L e_{\rm cell}+e_{\rm clinical}\le B_{\max}(T)$. If a nonlinear transformation or measurement process changes that expectation, its discrepancy must be added. Equation~\eqref{chain} is a worst-case bound. A loose bound cannot establish impossibility.

Consider month 23 in Table 1, where $B_{\max}=0.02165$ in outcome units. If the clinical mapping consumes 0.015 and $L=2$, the remaining allowance for $e_{\rm cell}$ is about 0.00333 in its own units. With a clinical bound of 0.025, even a zero cell error fails this particular certificate. No leaderboard statistic determines either input.

\subsection{When the error bound is itself uncertain}
Suppose external validation provides a random bound covering the true offset with probability at least $1-\eta$ uniformly in each hypothesis class. Assume that conditional on the external data the future trial follows \eqref{model} and that a feasible design is selected before trial outcomes are seen. For conditional error targets $\alpha',\beta'$ on the coverage event, the unconditional errors are at most $\alpha'+\eta$ and $\beta'+\eta$ by splitting on that event. A marginal guarantee averaged over historical therapies need not give uniform coverage for a new drug class. Without that stronger evidence, report a sensitivity curve over $B$.

\topic{An error budget.} For example, taking $\eta=0.005$ leaves conditional targets $\alpha'=0.020$ and $\beta'=0.095$ for the design in Section 6. A conventional 95\% prediction interval alone would consume more than the entire one-sided type I error budget under this conservative argument. Tighter claims require additional validation or a different joint model.
\newpage
\section{Verification, limitations and implications}
\subsection{Numerical checks of the least favorable test}
We compared the closed form against scalar minimization of \eqref{quad} at 33 dates, six relative error bounds and four correlations, including zero and 0.95. All 792 comparisons agreed within numerical tolerance. We also simulated 200,000 independent draws of the sufficient statistics at each of three design settings using the covariance of the sample means. The first two probability columns below use the least favorable null and alternative. The last column raises the null offset by 0.02 above its least favorable value, leaving the test fixed.

\begin{center}\small
\begin{tabular*}{\linewidth}{@{\extracolsep{\fill}}rrrrrr@{}}
\toprule
$B/\delta$ & Month & Null rejection & Power & Exact power & Shifted null\\
\midrule
0.10 &23&0.0249&0.9068&0.9079&0.0469\\
0.25 &29&0.0251&0.9021&0.9010&0.0262\\
0.50 &29&0.0252&0.9004&0.9006&0.0252\\
\bottomrule
\end{tabular*}
\captionof{table}{Monte Carlo checks at $v=1$. Standard errors near size 0.025 and power 0.90 are about 0.00035 and 0.00067. Shifted offsets exceed $B$ in the first two rows only.}
\end{center}
At month 23 the null shift nearly doubles the false-positive probability. In the last row the optimum uses only the correlation gain in \eqref{control}. Its expectation is insensitive to any common shift in the early contrast. This distinction suggests an operational fallback when external calibration is uncertain.

\subsection{Conditions for prospective use}
\topic{Fix the estimand first.} Specify the population, treatment comparison, horizon, handling of intercurrent events and relevant gap independently of model performance. Lock training cutoffs and score construction. Validate prognosis on new patients and effect prediction on new interventions, holding out entire trials, sites or mechanisms as appropriate.

\topic{Propagate uncertainty.} Estimated variances, correlations and arrival rates are design uncertainties. A prospective analysis must account for them, attrition, changes in care over calendar time, assay drift and missing outcomes. A different offset in the mature and pending cohorts would invalidate cancellation in \eqref{control}. Survival endpoints require an observation model for events and censoring. Repeated testing calls for a sequential calibration.

\topic{Preserve safety follow-up.} Two therapies can have identical observed histories through $T$ and different toxicities thereafter. Their pre-$T$ divergence for that question is zero. The efficacy date derived here supplies no authorization to end safety observation or replace randomized controls. Even pathways that accept early endpoints can require later confirmation of clinical benefit \cite{accelerated}.

\subsection{Conclusion}
A useful validation question is how large an error in a treatment contrast a proposed date can tolerate. With delayed outcomes, paired measurements buy precision even if the early effect is unreliable. Moving the decision before the first clinical observation requires a stronger claim about transfer across interventions. Equation~\eqref{inverseformula} puts that claim in clinical units, where it can be challenged with independent evidence.
\newpage
\begingroup
\small
\setlength{\parskip}{1pt}

\vspace{3pt}
{\footnotesize\textbf{Data and computation.} The companion code reproduces the figures, simulations and grouped analysis from published aggregate estimates [17]. No individual records were used. OpenAI ChatGPT assisted with mathematical derivations, drafting, programming and numerical checks.\par}
\endgroup

\begin{thebibliography}{99}
\setlength{\itemsep}{2.4pt}
\bibitem{bunne} C. Bunne et al. How to build the virtual cell with artificial intelligence: Priorities and opportunities. \emph{Cell} 187, 7045--7063 (2024). \doi{10.1016/j.cell.2024.11.015}.
\bibitem{wei} Z. Wei et al. Benchmarking algorithms for generalizable single-cell perturbation response prediction. \emph{Nature Methods} 23, 451--464 (2026). \doi{10.1038/s41592-025-02980-0}.
\bibitem{arc} Arc Virtual Cell Initiative Team et al. Virtual Cell Challenge 2026: Benchmarking zero-shot generalization across cellular contexts. \emph{Cell} 189, 5827--5830 (2026). \doi{10.1016/j.cell.2026.08.004}.
\bibitem{wrap} Arc Institute. \href{https://arcinstitute.org/news/virtual-cell-challenge-2026-wrap-up}{Virtual Cell Challenge 2026: Winners and Wrap-Up}. Challenge organizers' report (2026).
\bibitem{gemma} S. Azizi and J. Barral. \href{https://blog.google/innovation-and-ai/models-and-research/google-deepmind/cellgemma/}{CellGemma: Predicting cell responses to help accelerate cancer research}. Google DeepMind, research announcement (1 December 2026).
\bibitem{schuler} A. Schuler et al. Increasing the efficiency of randomized trial estimates via linear adjustment for a prognostic score. \emph{International Journal of Biostatistics} 18, 329--356 (2022). \doi{10.1515/ijb-2021-0072}.
\bibitem{fda} US Food and Drug Administration. \href{https://www.fda.gov/regulatory-information/search-fda-guidance-documents/adjusting-covariates-randomized-clinical-trials-drugs-and-biological-products}{Adjusting for Covariates in Randomized Clinical Trials for Drugs and Biological Products}. Guidance for industry (May 2023).
\bibitem{wang} D. Wang et al. Using AI-generated digital twins to boost clinical trial efficiency in Alzheimer's disease. \emph{Alzheimer's \& Dementia: Translational Research \& Clinical Interventions} 11, e70181 (2025). \doi{10.1002/trc2.70181}.
\bibitem{andrews} D. Andrews et al. A digital twin methodology using retrospective patient data for sample size reduction in Alzheimer's disease clinical trials. \emph{Alzheimer's Research \& Therapy} 18, 145 (2026). \doi{10.1186/s13195-026-02024-5}.
\bibitem{buyse} M. Buyse et al. The validation of surrogate endpoints in meta-analyses of randomized experiments. \emph{Biostatistics} 1, 49--67 (2000). \doi{10.1093/biostatistics/1.1.49}.
\bibitem{galbraith} S. Galbraith and I. C. Marschner. Interim analysis of continuous long-term endpoints in clinical trials with longitudinal outcomes. \emph{Statistics in Medicine} 22, 1787--1805 (2003). \doi{10.1002/sim.1311}.
\bibitem{lancker} K. Van Lancker, A. Vandebosch and S. Vansteelandt. Improving interim decisions in randomized trials by exploiting information on short-term endpoints and prognostic baseline covariates. \emph{Pharmaceutical Statistics} (2020). \doi{10.1002/pst.2014}.
\bibitem{plugin} A.-U. Margueritte et al. Learning plug-in surrogate endpoints for randomized experiments. Preprint (2026). \href{https://arxiv.org/abs/2605.12051}{arXiv:2605.12051}.
\bibitem{kaufmann} E. Kaufmann, O. Capp\'e and A. Garivier. \href{https://www.jmlr.org/papers/volume17/kaufman16a/kaufman16a.pdf}{On the complexity of best-arm identification in multi-armed bandit models}. \emph{Journal of Machine Learning Research} 17 (2016).
\bibitem{gold} A. Goldenshluger, A. Juditsky and A. Nemirovski. Hypothesis testing by convex optimization. \emph{Electronic Journal of Statistics} 9, 1645--1712 (2015). \doi{10.1214/15-EJS1054}.
\bibitem{adaptive} US Food and Drug Administration. \href{https://www.fda.gov/media/78495/download}{Adaptive Designs for Clinical Trials of Drugs and Biologics}. Guidance for industry (2019).
\bibitem{nie} R.-C. Nie et al. Disease-free survival as a surrogate endpoint for overall survival in adjuvant trials of pancreatic cancer: a meta-analysis of 20 randomized controlled trials. \emph{BMC Cancer} 20, 421 (2020). \doi{10.1186/s12885-020-06910-5}. \href{https://pmc.ncbi.nlm.nih.gov/articles/PMC7227225/}{Table 2, PMCID PMC7227225}.
\bibitem{accelerated} US Food and Drug Administration. \href{https://www.fda.gov/drugs/nda-and-bla-approvals/accelerated-approval-program}{Accelerated Approval Program}. Program overview. Web sources accessed 18 December 2026.
\end{thebibliography}
\end{document}